\documentclass[aps,prb,reprint,superscriptaddress,longbibliography]{revtex4-2}
\usepackage{graphicx}
\usepackage{amsmath,amssymb,amsfonts,amsthm,mathtools,bm}
\usepackage{booktabs,array}
\usepackage{xcolor}
\usepackage{hyperref}
\hypersetup{
  colorlinks=true,
  citecolor=blue,
  linkcolor=blue,
  urlcolor=blue,
  pdftitle={Entangled by Geometry: From Random Quantum Circuits to Random Tensor Networks},
  pdfauthor={Taisei Matsuo, Masayuki Ohzeki}
}
\providecommand{\tr}{\operatorname{Tr}}
\providecommand{\E}{\mathbb{E}}
\providecommand{\hc}{\mathrm{hc}}
\providecommand{\sq}{\mathrm{sq}}
\providecommand{\tri}{\mathrm{tri}}
\providecommand{\dual}{\mathrm{dual}}
\theoremstyle{plain}
\newtheorem{rtnTheorem}{Theorem}
\newtheorem{rtnCorollary}{Corollary}

\begin{document}
\title{Entangled by Geometry: \\From Random Quantum Circuits to Random Tensor Networks}
\author{Taisei Matsuo}
\email{matsuo.t.170a@m.isct.ac.jp}
\affiliation{Department of Physics, Institute of Science Tokyo, Tokyo 152-8551, Japan}
\author{Masayuki Ohzeki}
\email{mohzeki@tohoku.ac.jp}
\affiliation{Department of Physics, Institute of Science Tokyo, Tokyo 152-8551, Japan}
\affiliation{Graduate School of Information Sciences, Tohoku University, Miyagi 980-8564, Japan}
\affiliation{Research and Education Institute for Semiconductors and Informatics, Kumamoto University, Kumamoto 860-8555, Japan}
\affiliation{Sigma-i Co., Ltd., Tokyo 108-0075, Japan}

\begin{abstract}
We investigate how intragate noise and externally supplied entanglement affect the ability of quantum circuits to sustain extensive entanglement. Starting from a brickwork random quantum circuit (RQC), we consider three physical conditions: an ideal circuit, a circuit subject to intragate projective noise, and a circuit supplied with auxiliary entanglement. By replacing the corresponding Haar gate ensembles with Gaussian ensembles, we obtain square, honeycomb, and triangular random tensor networks (RTNs), respectively. We map these RTNs to permutation spin models and estimate their critical bond dimensions in the quenched limit using duality analysis and tensor renormalization. Both approaches predict increasing critical bond dimensions from triangular to square to honeycomb, with a volume law at $D=2$ on the square and triangular lattices but an area law on the honeycomb lattice. At $D=3$, all three are predicted to sustain a volume law. These results suggest that local dimension and network connectivity provide complementary routes to extensive entanglement. In particular, we conjecture that qutrit quantum computers can sustain extensive entanglement under intragate projective noise that destroys the volume law for qubits.
\end{abstract}
\maketitle
\section{Introduction}\label{sec:introduction}
A classical computer prepares configurations of classical registers and probability distributions over them. Encoding the registers locally in quantum states produces separable states, even when the registers share classical randomness \cite{b2}. Entangled states lie outside this set and provide a nonclassical resource for quantum computers \cite{b4,b5}.

Monitored random quantum circuits (RQCs) model how environmental noise affects this resource and can be realized on quantum processors \cite{b33,b6}. In a brickwork RQC, two-site Haar-random unitaries model gate operations, while local projective measurements between gate layers model environmental noise. The measurement probability $p$ per site controls the noise strength. Increasing $p$ drives an entanglement transition in the states conditioned on the measurement outcomes \cite{b31,b7,b8,b30}. The entropy of a long interval grows in proportion to its length at low $p$ (a volume law) and remains of order one at high $p$ (an area law). To retain extensive entanglement as a quantum computer grows in size, the robustness of the volume-law phase against environmental noise is therefore important.

In a conventional Haar RQC, both qubits and qutrits
exhibit a volume law at $p=0$ \cite{b9}.
In physical quantum computers, however, environmental
coupling also acts during gate execution \cite{b10}
and may suppress entanglement.
Conversely, supplying entanglement from external
sources may enhance it.
To investigate these effects, we distinguish noise
between gates (intergate noise) from noise during
gate execution (intragate noise) and set $p=0$.

In this work, we consider three physical conditions
of a brickwork RQC: an ideal circuit as a baseline,
a circuit subject to intragate projective noise,
and a circuit supplied with external entanglement.
To investigate their effects on entanglement through
a simpler statistical-mechanical description
\cite{b8,b30}, we replace the corresponding Haar gate
ensembles by Gaussian ensembles and construct random
tensor networks (RTNs).

For the ideal circuit, direct Gaussian replacement of
each gate gives a square RTN. To model intragate
projective noise, we split each gate into two Haar
factors acting on the same pair of sites and insert
a local projection on one intermediate qudit.
The projection restricts the degrees of freedom
available to the gate, and Gaussian replacement of
the two factors gives a honeycomb RTN.
Conversely, coupling neighboring gates in the same
layer through maximally entangled auxiliary pairs
supplies additional entanglement resources.
Gaussian replacement of the enlarged conditional
gates gives a triangular RTN.

Thus, the three physical conditions of the RQC
are encoded in different RTN geometries while
retaining the original staggered arrangement of
the system qudits.
The square lattice provides a common baseline:
intragate projection reduces the bulk coordination
from four to three, whereas the auxiliary pairs
increase it to six.
The honeycomb and triangular lattices are planar
duals, and the square lattice is self-dual.
This correspondence leads to our central question:
how does network geometry affect the local dimension
required to sustain a volume law?

Complex Gaussian RTNs map to permutation spin models
(PSMs) \cite{b11,b12}. Levy and Clark numerically observed
logarithmic entanglement scaling at $D=2$ in square-grid
RTNs with real Gaussian tensors \cite{b13}, whose replica
representation does not reduce to the PSM considered here.
From the bulk PSMs, Ohzeki predicted that the triangular
and square thresholds lie below two and the honeycomb
threshold lies between two and three \cite{b14,b15}. The physical threshold of the ordinary Gaussian ensemble is obtained in the quenched replica limit $q\to0$, whereas direct numerical contraction gives transition temperatures at integer $q\geq2$. On self-dual hierarchical lattices, Ito et al. compared exact real-space renormalization with duality and found that the choice of extrapolation affects the quenched estimate \cite{b16}.

Can the finite-replica critical points be followed smoothly to the quenched limit? The Gamma-function continuation of the duality equations provides a setting for this question. At $q=0,1$ the equations hold for every $D$. By regularizing both degeneracies, we prove that each lattice has a unique real-analytic duality critical branch for every real $q\geq0$. The duality thresholds increase strictly from triangular to square to honeycomb throughout this domain. These branches support smooth extrapolation and supply a reference point at $q=1$ between the numerical inputs and the quenched limit.

Independently, we rewrite each PSM exactly as a rank-four square tensor network and obtain its $q=2,3,4$ transition temperatures by the bond-weighted tensor renormalization group (BwTRG) \cite{b17}. The exact Ising solution benchmarks $q=2$. At $q=3$ the three effective exponents are consistent with a common universality class, and $q=4$ supplies the third input for nonlinear extrapolation. To choose a functional form, we compare linear, quadratic, and Pad\'{e} continuations at the unfitted $q=1$ endpoint. Pad\'{e} gives the closest agreement on each lattice, within 1\% in temperature.

At $q=0$, duality and the selected continuation both give
$D_{c,\tri}<D_{c,\sq}<2<D_{c,\hc}<3$.
This hierarchy reflects the correspondence between
entanglement resources in RQCs, network geometry in RTNs,
and spin ordering in PSMs.
Intragate projection restricts entanglement resources,
reduces the network connectivity, and raises the critical
bond dimension. Conversely, supplying entanglement through
auxiliary pairs increases the connectivity and lowers the
critical bond dimension. These effects are understood in
the PSMs through the number of ferromagnetic interactions
at each site, while the coupling on each bond remains
unchanged. Increasing local dimension and increasing
connectivity thus provide complementary routes to a
volume law. At $D=2$, the square and triangular RTNs
exhibit a volume law, whereas the honeycomb RTN exhibits
an area law. At $D=3$, all three exhibit a volume law.
Returning to the RQC, these results suggest that externally
supplied entanglement promotes extensive entanglement
and that increasing the local dimension enhances its
robustness against intragate noise. In particular, we
conjecture that qutrit quantum computers can sustain
extensive entanglement under intragate projective
environmental noise that destroys the volume law for qubits.

\section{Random tensor networks and replica mapping}\label{sec:model}
\subsection{From random quantum circuits to random tensor networks}
\begin{figure*}[t]
\centering
\includegraphics[width=\linewidth]{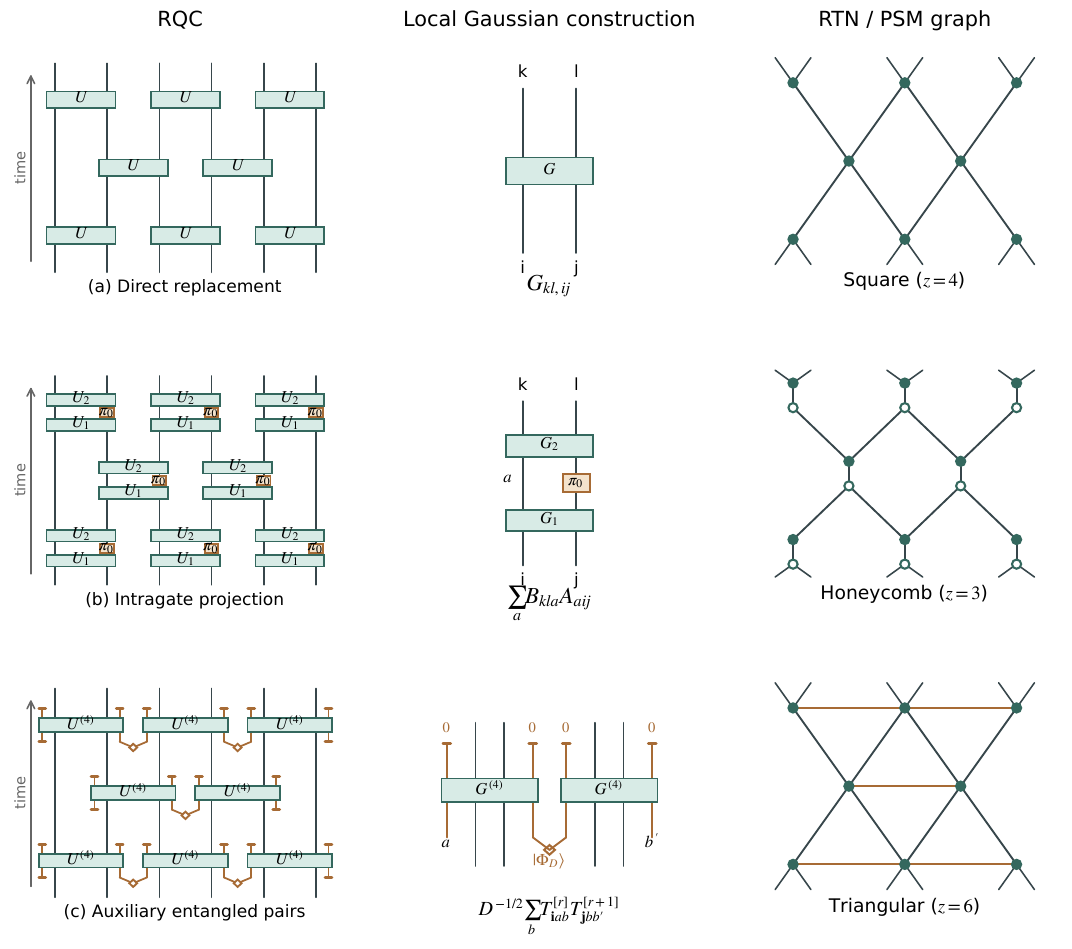}
\caption{Three constructions from the same staggered brickwork layout with $p=0$. Rows show (a) direct replacement of the two-site Haar gates $U$ by $G$; (b) intragate projection $P=I_D\otimes\pi_0$ with $\pi_0=|0\rangle\langle0|$ between two Haar factors $U_1,U_2$, followed by Gaussian replacement and absorption of the projected index; and (c) auxiliary maximally entangled pairs $|\Phi_D\rangle$ between neighboring gates, enlarged Haar gates $U^{(4)}$, and fixed auxiliary outputs. Time runs upward. The middle column shows the local Gaussian contractions and the right column the resulting RTN and PSM graphs. Each edge has bond dimension $D$ and the same PSM coupling $J$; the bulk coordination numbers are $4,3,6$, respectively.}
\label{fig:1}
\end{figure*}

Consider a chain of $D$-level sites initialized in a product state, with independent two-site Haar gates acting on alternating bonds. We set $p=0$ to eliminate intergate measurements. Starting from this common brickwork layout, we construct three Gaussian RTNs by leaving the gate resources unchanged, restricting them by an intragate projection, or supplying entanglement through auxiliary pairs. Figure~\ref{fig:1} illustrates the three constructions.

First, replace each Haar gate $U_{kl,ij}$ by a $D^2\times D^2$ Gaussian matrix $G_{kl,ij}$ with independent centered circular complex Gaussian entries of variance $v=D^{-2}$. Each index $i,j,k,l$ has dimension $D$. The matrix is thus a rank-four Gaussian tensor with two input and two output legs. Connecting these tensors along the original qudit wires gives a square-lattice RTN. Four-leg Gaussian networks in this circuit orientation have also been studied in connection with postselected measurements \cite{b18}.

Next, to introduce intragate noise into the RQC, represent each Haar gate in distribution as $U_2U_1$, where $U_1$ and $U_2$ are independent Haar gates acting on the original pair of sites. Their product is again Haar distributed. A computational-basis measurement of the second qudit between the two factors, conditioned on outcome zero, gives the operation $U_2PU_1$ with $P=I_D\otimes|0\rangle\langle0|$. Replacing $U_1,U_2$ by independent Gaussian matrices $G_1,G_2$ of variance $v$ gives
\begin{equation}
 (G_2PG_1)_{kl,ij}
 =\sum_{a=0}^{D-1}(G_2)_{kl,a0}(G_1)_{a0,ij}
 =\sum_{a=0}^{D-1}B_{kla}A_{aij},
 \label{eq:projected_components}
\end{equation}
where $A_{aij}:=(G_1)_{a0,ij}$ and $B_{kla}:=(G_2)_{kl,a0}$. Fixing the projected index leaves two rank-three tensors whose entries are independent Gaussian variables of variance $v$. The tensors $A$ and $B$ are mutually independent because $G_1$ and $G_2$ are drawn independently. The surviving index $a$ has dimension $D$, as do the four external legs. Applying Eq.~\eqref{eq:projected_components} to every gate splits each vertex of the square network into two trivalent vertices joined by a single bond, giving a uniform honeycomb RTN. The intragate projection in the RQC is absorbed into the two Gaussian tensors, while the system wires retain the original brickwork layout.

Conversely, to supply entanglement to the gates, attach a left and a right auxiliary qudit to each original two-site gate. Each neighboring pair of gates in a layer shares $|\Phi_D\rangle=D^{-1/2}\sum_{a=0}^{D-1}|a,a\rangle$, one half at each gate. Such pairs connected by local maps give the bonds of valence-bond and projected entangled-pair constructions \cite{b27,b28}. Enlarge each gate to a four-qudit Haar unitary $U^{(4)}\in\mathrm U(D^4)$ acting on the two system and two auxiliary qudits, and condition both auxiliary outputs on zero. Replacing $U^{(4)}$ by an independent-entry Gaussian matrix $G^{(4)}$ gives the local tensor

\[
 T_{klijab}:=\langle k,l,0,0|G^{(4)}|i,j,a,b\rangle
 =(G^{(4)})_{kl00,ijab}.
\]
The six free indices select distinct independent Gaussian entries. Let $r$ and $r+1$ label neighboring gates within a layer and let $\boldsymbol i,\boldsymbol j$ denote their four system indices. The auxiliary pair between them gives the contraction

\[
\begin{aligned}
 &\sum_{b,a'=0}^{D-1} T^{[r]}_{\boldsymbol i ab}
 \frac{\delta_{ba'}}{\sqrt D}T^{[r+1]}_{\boldsymbol j a'b'}\\
 &\qquad=\frac{1}{\sqrt D}\sum_{b=0}^{D-1}
 T^{[r]}_{\boldsymbol i ab}T^{[r+1]}_{\boldsymbol j bb'}.
\end{aligned}
\]
Thus the fixed auxiliary outputs are absorbed into the rank-six tensors, and the shared auxiliary index becomes a bond of dimension $D$. Independent Gaussian matrices at different gates give independent tensors. Applying this construction throughout the brickwork adds two same-layer bonds to the four system bonds at every bulk vertex, giving the uniform triangular RTN. The three circuit constructions therefore encode the restriction or supply of entanglement resources in the geometry of the corresponding Gaussian network.

\subsection{Replica mapping to permutation spin models}
To compare the entanglement transitions on the three lattices, we use the common replica representation of Gaussian RTNs \cite{b11,b12}. A bulk tensor $T$ at a vertex of degree $z_G$ on a lattice $G$ belongs to $(\mathbb C^D)^{\otimes z_G}$. Its entries are independent centered circular complex Gaussian variables of variance $v$ (the choice of overall variance affects only scalar factors), and tensors at different vertices are independent. For $q$ positive integer replicas, Wick's theorem gives
\begin{equation}
 \E\left[\prod_{r=1}^{q}T_{\boldsymbol i_r}\overline{T}_{\boldsymbol j_r}\right]
 =v^q\sum_{\sigma\in S_q}\prod_{r=1}^{q}
 \delta_{\boldsymbol i_r,\boldsymbol j_{\sigma(r)}}.
 \label{eq:gaussian_wick}
\end{equation}
Each Wick permutation therefore labels one spin at a vertex. On a shared bond of dimension $D$, contracting the permutations $\sigma$ and $\tau$ at neighboring vertices gives
\begin{equation}
 \tr(\Pi_\sigma^\dagger\Pi_\tau)=D^{C(\sigma^{-1}\tau)},
 \label{eq:replica_bond}
\end{equation}
where $\Pi_\sigma$ permutes the $q$ copies of $\mathbb C^D$ and $C(g)$ counts cycles including fixed points. Each cycle closes one index loop and contributes a factor $D$. A normalized auxiliary pair contributes the same weight multiplied by $D^{-q}$. Absorbing these factors and the vertex factors $v^q$ into a spin-independent prefactor, we obtain the bulk permutation spin model common to all three lattices \cite{b12,b14},
\begin{equation}Z_G(q,D)=\sum_{\{\sigma_i\in S_q\}}\prod_{\langle ij\rangle\in E_G}D^{C(\sigma_i^{-1}\sigma_j)}.\label{eq:model}\end{equation}
where $E_G$ is the edge set of the lattice. The Hamiltonian is $H_G=-J\sum_{\langle ij\rangle\in E_G}C(\sigma_i^{-1}\sigma_j)$, with $\log D=\beta J=1/T$ in units $J=1$. All edges carry the same ferromagnetic coupling; only the set of interacting pairs differs.

The three constructions can now be compared with Haar averaging. A two-site Haar gate assigns separate input and output permutations $\sigma,\tau$ and gives wire weights $W_s(g)=D^{C(g)}$ and internal weights $W_d(g)=\mathrm{Wg}_{D^2}(g)$, where $g=\sigma^{-1}\tau$ \cite{b8,b30,b32}. Direct Gaussian replacement identifies these two permutations by Eq.~\eqref{eq:gaussian_wick}. In the intragate-projection construction, Eqs.~\eqref{eq:projected_components} and \eqref{eq:replica_bond} instead give two spins coupled by a surviving bond. For the enlarged four-qudit gate the Haar weight is $\mathrm{Wg}_{D^4}$, and Gaussian replacement again leaves a single spin, now connected to two additional neighbors through the auxiliary bonds. Up to spin-independent factors, the effective internal weights and the new auxiliary weights are
\begin{equation}
\begin{array}{c|c|c}
 & W_d(g) & W_{\rm aux}(g)\\ \hline
\text{square} & \delta_{g,e} & -\\
\text{honeycomb} & D^{C(g)} & -\\
\text{triangular} & \delta_{g,e} & D^{C(g)}
\end{array}
\label{eq:wg_replacement}
\end{equation}
where $e$ is the identity permutation. The delta weight contracts the input and output vertices into a single spin, as also occurs in the large-$D$ Haar analysis of Ref.~\cite{b8}. Here the weights follow at finite $D$ from the specified Gaussian constructions. After contraction the three graphs differ only in connectivity; every surviving edge carries the same cycle-count weight in Eq.~\eqref{eq:replica_bond}.

\subsection{The quenched replica limit}
The replica representation above gives the bulk statistical-mechanical model at integer $q$. To identify the replica limit relevant to RTN entanglement, contract its internal legs to obtain a pure boundary vector $|\Psi\rangle$ \cite{b11,b12}. Write $\Omega=|\Psi\rangle\langle\Psi|$, $\mathcal N=\tr\Omega$, and $\rho_A=\tr_{\bar A}\Omega/\mathcal N$ for a boundary interval $A$. We sample the Gaussian tensors independently and normalize each realization. The quenched R\'{e}nyi entropy is
\begin{equation}\overline S_n(A)=\frac{1}{1-n}\E[\log\tr\rho_A^n].\end{equation}
If $R_n=\tr[(\tr_{\bar A}\Omega)^n]$, the replicated moments are $Z_A=\E[R_n^m]$ and $Z_0=\E[\mathcal N^{nm}]$. Both equal one at $m=0$. Their logarithmic derivatives give
\begin{equation}\overline S_n(A)=\frac{1}{1-n}\lim_{m\to0}\frac1m\log\frac{Z_A}{Z_0}.\label{eq:quenched}\end{equation}
With integer $n\geq2$ fixed, positive integer $m$ gives $q=nm$ replicas, so the quenched limit $m\to0$ corresponds to $q\to0$. The two moments have the same bulk PSM in Eq.~\eqref{eq:model} but different boundary conditions: $m$ disjoint $n$-cycles impose a twist on $A$ in $Z_A$, whereas $Z_0$ has identity boundary conditions. When the bulk orders, the twist acquires an extensive free-energy cost and the boundary entropy obeys a volume law. In the disordered phase, away from criticality, the cost stays of order one and the entropy obeys an area law \cite{b8,b12,b29}. The continuous bulk parameter $D>1$ thus lets us estimate which integer RTN bond dimensions fall on each side of the transition. Numerical contraction of Eq.~\eqref{eq:model} uses integer $q\geq2$. To reach the quenched threshold we first examine how duality connects finite replicas to $q=0$.

\section{Duality and analytic critical branches}\label{sec:duality}
\subsection{Regularization and lattice ordering}\label{sec:regularization}
To ask whether finite-replica thresholds connect smoothly to the quenched limit, we use a continuation of the duality equations. An analytical estimate of the ordering threshold in Eq.~\eqref{eq:model} comes from matching principal Boltzmann factors under duality. We use Ohzeki's square-lattice estimate and the paired star--triangle estimates for the honeycomb and triangular lattices \cite{b14,b15}. The sum over a single relative permutation introduces the cycle-count generating function
\begin{equation}Z_q(a)=\sum_{\pi\in S_q}a^{C(\pi)}=\prod_{j=0}^{q-1}(a+j)=\frac{\Gamma(a+q)}{\Gamma(a)}.\end{equation}
The Gamma ratio continues the duality equations to real $q$. With $D_G$ denoting the candidate critical dimension, the equations are
\begin{equation}D_{\sq}^q=\frac{Z_q(D_{\sq})}{\sqrt{\Gamma(q+1)}},\label{eq:dual_sq}\end{equation}
\begin{equation}Z_q(D_{\hc}^3)=\frac{Z_q(D_{\hc})^3}{\Gamma(q+1)},\label{eq:dual_hc}\end{equation}
\begin{equation}(D_{\tri}D_{\hc})^q=\frac{Z_q(D_{\tri})Z_q(D_{\hc})}{\Gamma(q+1)}.\label{eq:dual_pair}\end{equation}
The honeycomb root in Eq.~\eqref{eq:dual_hc} fixes the triangular root through Eq.~\eqref{eq:dual_pair}. This is the paired construction of Ref.~\cite{b15}, which also studies a separate constrained triangular-block diagnostic. At $q=2$ these equations recover the Ising critical points. For general $q$ their roots give duality estimates of the PSM transitions.

At $q=0$ and $q=1$, the identities $Z_0(a)=1$ and $Z_1(a)=a$ make all three equations hold for every bond dimension. To follow the finite-replica roots through these points, let $F(q,D)=0$ denote the logarithmic equations in Appendix~\ref{app:proof}. Their common factors can be removed by defining
\begin{equation}H(q,D)=\frac{F(q,D)}{q(q-1)}.\label{eq:reg}\end{equation}
Away from $q=0,1$, $F=0$ and $H=0$ have the same solutions. Joint real analyticity extends $H$ across the two zeros with
\begin{equation}H(0,D)=-\partial_q F(0,D),\qquad H(1,D)=\partial_q F(1,D).\label{eq:reglim}\end{equation}
Thus the endpoint equation for a continued root is
\begin{equation}\partial_qF(r,D)=0,\qquad r=0,1.\label{eq:endpoint}\end{equation}
In Appendix~\ref{app:proof}, strict monotonicity and the boundary values give a unique root at each $q$. The nonzero scalar derivatives and nonsingular coupled Jacobian then allow the analytic implicit function theorem to join the roots into global branches.
\begin{rtnTheorem}[Global existence, uniqueness, and analyticity of the duality critical branches]\label{thm:dual_branches}
For the Gamma-function continuation above and every real $q\geq0$, the regularized square and honeycomb equations each have exactly one solution with $D>1$. The honeycomb solution determines exactly one triangular solution with $D_{\tri}>1$ through the paired equation. For each lattice these solutions form a unique real-analytic function
\begin{equation}D_c^{\dual}:[0,\infty)\longrightarrow(1,\infty).\end{equation}
At $q=0$, real analyticity means that the function extends real analytically to an open neighborhood of zero.
\end{rtnTheorem}
For each lattice, the map $D\mapsto1/\log D$ is positive and real analytic on $(1,\infty)$. It follows from Theorem~\ref{thm:dual_branches} that the duality temperature $T_c^{\dual}(q)=1/\log D_c^{\dual}(q)$ is positive and real analytic for every $q\geq0$.
\begin{rtnCorollary}[Strict ordering]\label{cor:strict_ordering}For every real $q\geq0$,
\[D_{c,\tri}^{\dual}(q)<D_{c,\sq}^{\dual}(q)<D_{c,\hc}^{\dual}(q).\]
\end{rtnCorollary}
\begin{proof}The logarithmic forms of Eqs.~\eqref{eq:dual_sq}--\eqref{eq:dual_pair} give
\[\begin{aligned}H_{\hc}(q,D)&=3H_{\sq}(q,D)-H_{\sq}(q,D^3),\\H_{\tri\hc}(q,D_{\tri},D_{\hc})&=H_{\sq}(q,D_{\tri})+H_{\sq}(q,D_{\hc})\end{aligned}\]
including $q=0,1$ by analytic extension. At the square-lattice root $D_{\sq}$, strict monotonicity gives $H_{\hc}(q,D_{\sq})=-H_{\sq}(q,D_{\sq}^3)<0$. Since $H_{\hc}$ is strictly increasing, $D_{\sq}<D_{\hc}$. The paired condition then gives $H_{\sq}(q,D_{\tri})=-H_{\sq}(q,D_{\hc})<0$, so $D_{\tri}<D_{\sq}$.\end{proof}
For each lattice $G$, let $\mathcal V_G^{\dual}$ be the set of $(q,D)$ with $q\geq0$ and $D>D_{c,G}^{\dual}(q)$. Corollary~\ref{cor:strict_ordering} gives
\[\mathcal V_{\hc}^{\dual}\subsetneq\mathcal V_{\sq}^{\dual}\subsetneq\mathcal V_{\tri}^{\dual}.\]
Where duality predicts order on the honeycomb lattice, it also predicts order on the square and triangular lattices. Below the triangular threshold all three are on the disordered side. The relative advantage for ordering thus persists throughout the continued replica domain.
\subsection{Endpoints of the continued branches}
The regularized roots at $r=0,1$ now belong to the same branches as the integer-replica solutions. To determine them, use $\partial_q\log Z_q(a)=\psi(a+q)$, with $\psi=\Gamma'/\Gamma$, in Eq.~\eqref{eq:endpoint}. This gives
\begin{equation}\log D_{\sq}+\tfrac12\psi(r+1)-\psi(D_{\sq}+r)=0,\label{eq:end_sq}\end{equation}
\begin{equation}\psi(D_{\hc}^3+r)-3\psi(D_{\hc}+r)+\psi(r+1)=0,\label{eq:end_hc}\end{equation}
\begin{equation}\log(D_{\tri}D_{\hc})-\psi(D_{\tri}+r)-\psi(D_{\hc}+r)+\psi(r+1)=0.\label{eq:end_pair}\end{equation}
At $r=0$, $\psi(1)=-\gamma$ gives the known quenched duality equations \cite{b14,b15}. Their solutions are $D_c^{\dual}(0)=1.475662$, $1.882008$, and $2.634929$ for the triangular, square, and honeycomb lattices, respectively. At $r=1$ the same construction with $\psi(2)=1-\gamma$ gives $D_c^{\dual}(1)=1.625734$, $2.188599$, and $3.257056$ in the same order. Here $\gamma$ is Euler's constant.

The quenched endpoint gives a duality estimate of the physical threshold. The other regularized endpoint, at $q=1$, lies between this target and the integer replicas accessible numerically. It will serve as a reference for choosing an extrapolation form (see also Appendix~\ref{app:normalization}). We now obtain the finite-replica temperatures directly from the PSM.

\section{Finite-replica numerical analysis}\label{sec:method}
\subsection{From lattice interactions to a square tensor network}
For integer $q$, each site in Eq.~\eqref{eq:model} has $q!$ spin states. To evaluate its partition function without enumerating all spin configurations, we represent the interactions on each lattice by a network of rank-four tensors and use the same square-network contraction for all three. In the following, $a,b,\ldots$ label permutation spins, and $W_{ab}=\exp[\beta C(ab^{-1})]$.

\begin{figure*}[t]
\centering
\includegraphics[width=0.96\linewidth]{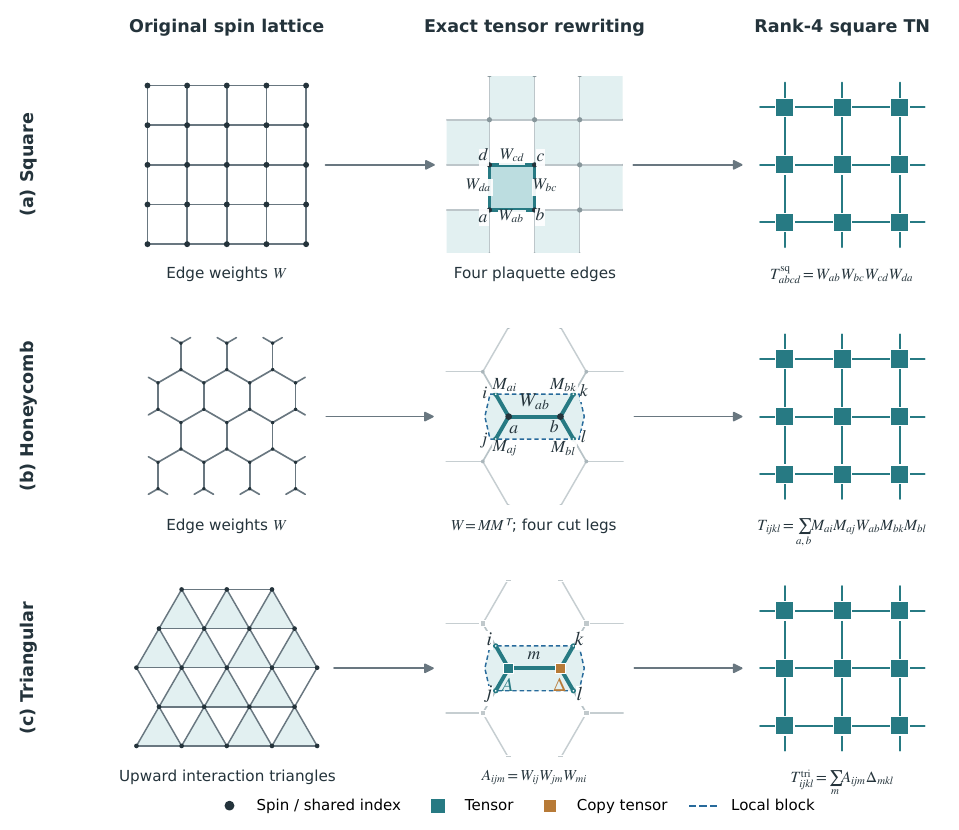}
\caption{Exact rewriting of the three PSMs as rank-four square networks. The middle column identifies each local tensor in the original graph. Four weights are grouped around a square plaquette, leaving its corner spins free. A honeycomb pair contains one internal edge and four external half-edge factors. For the triangular lattice, an upward-triangle interaction tensor and a vertex copy tensor share one contracted index. Each construction leaves four external legs and preserves the partition function before truncation.}
\label{fig:2}
\end{figure*}

On the square lattice, choose one color of a checkerboard of plaquettes. Each edge occurs once, and the product of its plaquette's four edge weights defines
\[\mathsf T^{\sq}_{abcd}=W_{ab}W_{bc}W_{cd}W_{da}.\]
The four corner spins are free indices. Each is summed when the two selected plaquettes meeting at that vertex are joined.

On the honeycomb lattice, factor $W=MM^{\mathsf T}$ with the symmetric square root $M=W^{1/2}$. For integer $q$, $D\geq q-1$ suffices for $W$ to be positive semidefinite. All honeycomb grids used here satisfy this condition with $D=e^\beta$. Pair the endpoints of an edge along a fixed bond direction, leaving two exterior half-edges on each side. Summing the two original spins gives
\begin{equation}\mathsf T^{\hc}_{ijkl}=\sum_{a,b}M_{ai}M_{aj}W_{ab}M_{bk}M_{bl}.\end{equation}
These pairs tile the lattice and give square-network connectivity, as in Appendix A.1.1 of Ref.~\cite{b19}.

On the triangular lattice, every edge belongs to exactly one upward triangle and every vertex is shared by three upward triangles. Assign the interaction weights to the triangles and enforce equality of the three copies of each vertex spin with a copy tensor,
\begin{equation}\mathsf A_{abc}=W_{ab}W_{bc}W_{ca},\qquad\Delta_{abc}=\delta_{ab}\delta_{bc}.\end{equation}
The incidence graph of triangles and vertices is bipartite honeycomb. Related triangular Ising constructions use local plaquette constraints and copy tensors \cite{b20,b21}. Pair each $\mathsf A$ with one adjacent $\Delta$ along a fixed bond direction, giving
\begin{equation}\mathsf T^{\tri}_{ijkl}=\sum_m\mathsf A_{ijm}\Delta_{mkl}=W_{ij}W_{jk}W_{ki}\delta_{kl}.\end{equation}
Appendix A.1.2 of Ref.~\cite{b19} gives an alternative triangular-lattice factorization using singular-value decomposition. The three constructions in Fig.~\ref{fig:2} preserve the partition function exactly. Truncation enters only in the subsequent renormalization.

\subsection{Contraction, peak detection, and finite-size scaling}
We contract each square network by BwTRG with bond-weight parameter $k=-1/2$ \cite{b17,b22}. At each step we split the rank-four tensor in the two diagonal directions by singular-value decomposition. We retain at most $D_{\mathrm{cut}}$ singular values in each split, assigning $s^{(1-k)/2}$ to each site factor and $s^k$ to the bond. Contracting four site factors with the bond weights of the preceding step gives the new tensor. The initial bond weights are identities. The cutoffs for $q=2,3,4$ are $(32,32,90)$ on the triangular and square lattices and $(32,32,64)$ on the honeycomb lattice.

We accumulate the tensor normalizations through the final periodic contraction to obtain the log-partition quantity $\phi_\ell(\beta)$. Two successive numerical derivatives on the sampled inverse-temperature coordinates give $C_{v,\ell}=\beta^2\partial_\beta^2\phi_\ell$. We use the grid maximum to locate the finite-system peak, $T_{\mathrm{peak}}=1/\beta_{\mathrm{peak}}$. Appendix~\ref{app:peaks} gives the grids and peak temperatures.

Each update halves the tensor count. A single final tensor thus represents $N_T=2^\ell$ initial rank-four tensors. In the periodic networks there is one triangle--copy pair per triangular spin, one selected square plaquette per two square spins, and one honeycomb block per two honeycomb spins. Hence $N_{\mathrm{spin}}=\alpha_G N_T$ with $\alpha_{\tri}=1$ and $\alpha_{\sq}=\alpha_{\hc}=2$. The depths $\ell=9,11,13,15$ on the triangular lattice and $8,10,12,14$ on the other two lattices give the same four physical sizes, $N_{\mathrm{spin}}=512,2048,8192,32768$. At fixed shape the linear extent is $R\propto N_{\mathrm{spin}}^{1/2}$.

For $q=2,3$, the shift of the four peak temperatures with size gives the bulk transition estimate. In terms of the usual linear-size exponent $\nu_q$ the fit reads
\begin{equation}T_{\mathrm{peak}}(N_{\mathrm{spin}},q)=T_c^{\mathrm{TRG}}(q)+B_q N_{\mathrm{spin}}^{-1/(2\nu_q)}.\label{eq:fss}\end{equation}
The code fits $T_c^{\mathrm{TRG}}(q)+A_q N_T^{-1/\nu_{\mathrm{fit},q}}$. Substituting $N_T=N_{\mathrm{spin}}/\alpha_G$ gives $2\nu_q=\nu_{\mathrm{fit},q}$ and $B_q=A_q\alpha_G^{1/\nu_{\mathrm{fit},q}}$ with the same intercept. At each $q$ we fit the intercept, amplitude, and exponent by unweighted nonlinear least squares.
\subsection{Finite-replica transition temperatures}
The $q=2$ model benchmarks the lattice representations and peak-based estimates against the Ising solution. Equal and unequal permutation spins have weights $D^2$ and $D$, respectively, giving Ising coupling $K=\tfrac12\log D$. In the temperature convention of Sec.~\ref{sec:model}, the exact values from Refs.~\cite{b34,b35} are
\begin{equation}\begin{aligned}T_{c,\tri}^{\mathrm{exact}}(2)&=2/\log3,\\T_{c,\sq}^{\mathrm{exact}}(2)&=1/\log(1+\sqrt2),\\T_{c,\hc}^{\mathrm{exact}}(2)&=1/\log(2+\sqrt3).\end{aligned}\end{equation}
Table~\ref{tab:finite} gives the numerical estimates and cutoffs. The relative differences from the exact temperatures are $0.1050\%$, $0.0265\%$, and $0.0594\%$ on the triangular, square, and honeycomb lattices. In the same order, $\nu_{\mathrm{fit},2}=(2.023,2.088,2.016)$ gives $\nu_2=(1.0115,1.0440,1.0080)$, close to the exact value $\nu=1$.

\begin{table}[!htbp]\centering\small
\caption{Finite-replica TRG transition estimates. The $q=2,3$ values are finite-size extrapolations; the $q=4$ values are directly sampled peaks.}\label{tab:finite}
\begin{tabular}{lrrrrr}\toprule
 Lattice&$q$&$D_{\rm cut}$&$T_c^{\rm TRG}(q)$&$T_c^{\rm exact}(2)$&Difference (\%)\\\midrule
 Triangular&2&32&1.822390&1.820478&0.1050\\Triangular&3&32&1.694705&--&--\\Triangular&4&90&1.617647&--&--\\
Square&2&32&1.134292&1.134593&0.0265\\Square&3&32&1.057733&--&--\\Square&4&90&1.009174&--&--\\
Honeycomb&2&32&0.759777&0.759326&0.0594\\Honeycomb&3&32&0.709599&--&--\\Honeycomb&4&64&0.675676&--&--\\\bottomrule\end{tabular}\end{table}

At $q=3$ the transition temperatures decrease from 1.694705 on the triangular lattice to 1.057733 on the square and 0.709599 on the honeycomb lattice. The fitted exponents $\nu_{\mathrm{fit},3}=(1.402,1.367,1.404)$ yield effective linear-size exponents $(0.7010,0.6835,0.7020)$. Their relative spread of about $2.7\%$ is consistent with a common universality class despite the different transition temperatures.

At $q=4$ the peak remains at the same sampled inverse temperature at all four sizes on each lattice. At this resolution the size shift is unresolved, so we use the observed temperatures 1.617647, 1.009174, and 0.675676 as the third finite-replica inputs. Appendix~\ref{app:stability} compares the $q=3,4$ estimates under alternative numerical settings. These three temperatures per lattice supply the inputs for continuation to the quenched limit.

\section{Replica continuation and entanglement transitions}\label{sec:results}
\subsection{Selecting the continuation at an unfitted endpoint}\label{sec:continuation_selection}
The finite-replica data in Table~\ref{tab:finite} must be continued below $q=2$ to reach the quenched limit. The real analyticity of the duality temperatures established in Sec.~\ref{sec:regularization} supports using smooth continuations, but three data points admit different functional forms. We compare an unweighted linear least-squares fit $a_1+b_1q$, a quadratic interpolant $a_2+b_2q+c_2q^2$, and a Pad\'{e}-type rational interpolant. Rational approximations have a long history in statistical mechanics \cite{b23}, and Ito et al. examined rational replica extrapolation on hierarchical lattices \cite{b16}. Here the $[1/1]$ form is determined by the three discrete TRG temperatures,
\begin{equation}T_c^{\mathrm P}(q)=\frac{a+bq}{1+cq}.\label{eq:pade}\end{equation}
The corresponding critical bond dimension is $D_c^{\mathrm P}(q)=\exp[1/T_c^{\mathrm P}(q)]$.
The denominator allows nonpolynomial curvature with the same number of parameters as the quadratic interpolant. All three forms use the numerical $q=2$ input from the Ising benchmark.

\begin{figure*}[t]
\centering
\includegraphics[width=\linewidth]{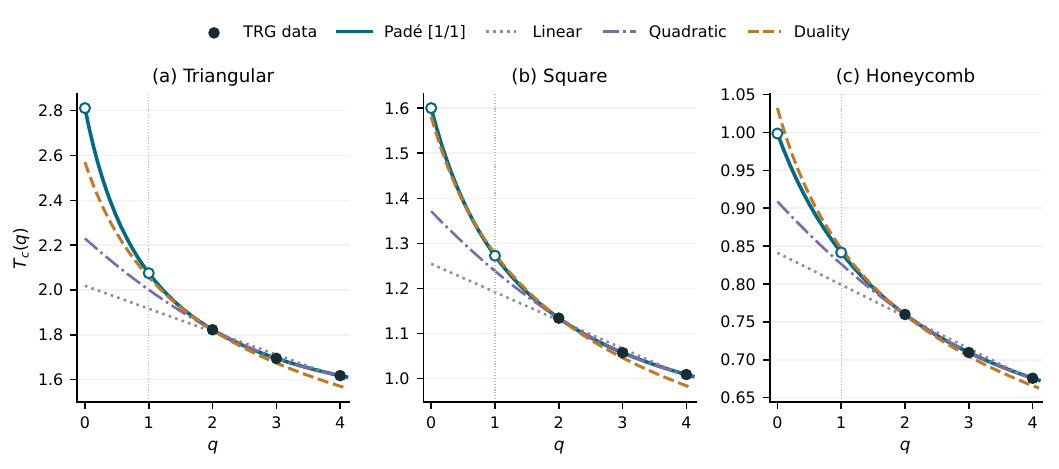}
\caption{Replica continuation on (a) triangular, (b) square, and (c) honeycomb lattices. Filled points are finite-replica TRG estimates in Table~\ref{tab:finite}. Lines show Pad\'{e}, affine least-squares, and quadratic fits together with duality estimates of Sec.~\ref{sec:duality}. Open circles show the $q=0,1$ evaluations of the same Pad\'{e} function on each lattice. The conversion $D_c=\exp(1/T_c)$ gives the bond dimensions in Table~\ref{tab:endpoints}.}
\label{fig:3}
\end{figure*}

The $q=1$ duality endpoint lies outside the fitted interval and between it and $q=0$. It therefore provides an independent estimate against which to select the continuation. For any candidate, define the relative temperature discrepancy as $\delta_T(r)=100\%\,|T_c^{\mathrm{fit}}(r)/T_c^{\dual}(r)-1|$ for $r=0,1$.
Figure~\ref{fig:3} compares the three curves with the finite-replica data and the duality estimates. In triangular, square, and honeycomb order, $T_c^{\mathrm P}(1)=(2.075002,1.272880,0.841575)$ differs from duality by $(0.837,0.300,0.625)\%$. The quadratic differences are $(2.774,2.966,2.439)\%$ and the affine differences are $(6.874,6.621,5.638)\%$. The Pad\'{e} continuation comes closest on every lattice, so we use that same function to evaluate the quenched limit.
\subsection{Quenched critical dimensions and integer bond dimensions}
At $q=0$ the same Pad\'{e} function gives $T_c^{\mathrm P}(0)=a$ and $D_c^{\mathrm P}(0)=\exp(1/a)$. The three temperatures are $T_{c,\tri}^{\mathrm P}(0)=2.811479$, $T_{c,\sq}^{\mathrm P}(0)=1.600215$, and $T_{c,\hc}^{\mathrm P}(0)=0.998628$.
The corresponding bond dimensions are 1.427157, 1.868089, and 2.722019. The temperatures differ from the $q=0$ duality estimates by $9.40\%$, $1.19\%$, and $3.25\%$, respectively. Both approaches put the thresholds on the same sides of the physical integer dimensions (Table~\ref{tab:endpoints}), supporting the predicted hierarchy \cite{b14,b15}
\begin{equation}D_{c,\tri}<D_{c,\sq}<2<D_{c,\hc}<3.\label{eq:hierarchy}\end{equation}
\begin{table}[!htbp]\centering\small\caption{Critical bond dimensions from Pad\'{e} continuation of the TRG temperatures and from duality. Each lattice's Pad\'{e} endpoints follow from a single fit to Table~\ref{tab:finite}. Duality endpoints satisfy Eqs.~\eqref{eq:end_sq}--\eqref{eq:end_pair}. The last two columns give quenched phases predicted by both estimates at $D=2,3$. Relative temperature difference at $q=1$ is defined in Sec.~\eqref{sec:continuation_selection}.}\label{tab:endpoints}
\resizebox{\linewidth}{!}{\begin{tabular}{lrrrrrcc}\toprule
 Lattice&$D_c^{\rm P}(0)$&$D_c^{\dual}(0)$&$D_c^{\rm P}(1)$&$D_c^{\dual}(1)$&$\delta_T(1)$ (\%)&$D=2$&$D=3$\\\midrule
 Triangular&1.427157&1.475662&1.619192&1.625734&0.837&volume law&volume law\\Square&1.868089&1.882008&2.193767&2.188599&0.300&volume law&volume law\\Honeycomb&2.722019&2.634929&3.281330&3.257056&0.625&area law&volume law\\\bottomrule\end{tabular}}\end{table}

\begin{figure*}[t]
\centering
\includegraphics[width=0.9\linewidth]{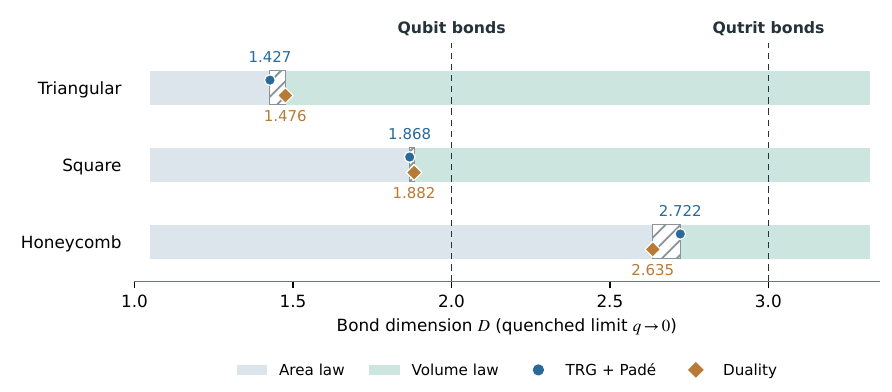}
\caption{Entanglement phases predicted in the quenched limit. Hatching spans the interval between TRG-based Pad\'{e} and duality estimates of the critical dimension for each lattice. Its width measures the difference between the estimates and carries no statistical confidence level. At $D=2$ both approaches predict a volume law on triangular and square lattices and an area law on the honeycomb lattice. At $D=3$ they predict a volume law on all three.}
\label{fig:4}
\end{figure*}

As Fig.~\ref{fig:4} illustrates, changing only the lattice at $D=2$ takes the boundary from a volume law on triangular and square networks to an area law on the honeycomb network. At $D=3$, all three networks lie on the volume-law side. Both polynomial fits place the square threshold above two and the honeycomb threshold above three. They would reverse the predicted phases for the square network at $D=2$ and the honeycomb network at $D=3$.
Two checks probe these quenched phase assignments. Varying the directly sampled $q=4$ input over half a grid spacing preserves them among continuations with $\delta_T(1)<1\%$ (Appendix~\ref{app:fits}). Replacing the $q=3$ input alone or both $q=3,4$ inputs by estimates obtained with alternative cutoffs, sizes, and grids also preserves them (Appendix~\ref{app:stability}).

\section{Summary and discussion}\label{sec:discussion}
We have constructed square, honeycomb, and triangular Gaussian RTNs from a common brickwork circuit layout and studied their geometry-dependent entanglement transitions through the corresponding permutation spin models. By regularizing the duality equations at $q=0$ and $q=1$, we proved global existence, uniqueness, and real analyticity of the duality critical branches for real $q\geq0$. Independently, BwTRG provided finite-replica transition temperatures at $q=2,3,4$, and comparison with the unfitted $q=1$ duality endpoint selected Pad\'{e} continuation.

The duality critical dimensions obey $D_{c,\tri}^{\dual}(q)<D_{c,\sq}^{\dual}(q)<D_{c,\hc}^{\dual}(q)$ throughout this domain, and the finite-replica BwTRG temperatures show the corresponding reverse ordering. At the quenched endpoint, both duality and the selected continuation predict $D_{c,\tri}<D_{c,\sq}<2<D_{c,\hc}<3$. Their common integer-dimension phase classification persists under the input variations examined in Appendices~\ref{app:fits} and \ref{app:stability}.

This hierarchy has a natural statistical-mechanical interpretation. Although the ferromagnetic coupling $J$ is the same on every edge, the sum of couplings incident on a bulk spin is $3J$, $4J$, or $6J$ on the honeycomb, square, or triangular lattice, respectively. More neighbors contribute alignment-favoring interactions, consistent with the observed hierarchy of critical temperatures $T_{c,\hc}<T_{c,\sq}<T_{c,\tri}$, since $T_c=1/\log D_c$. Increasing the coordination and increasing the local dimension $D$ therefore favor ordering through distinct mechanisms: the former increases the number of interaction terms at a vertex, while the latter increases the dimensionless strength $\beta J=\log D$ of each term.

The complementarity of these mechanisms is particularly clear on the honeycomb lattice: at $D=2$ the predicted phase obeys an area law, whereas increasing $D$ to three at fixed geometry or changing the geometry to square or triangular at fixed $D=2$ reaches the volume-law side. Figure~\ref{fig:1} gives this complementarity a circuit interpretation. Relative to the square network, an intragate projection restricts the available degrees of freedom and reduces the coordination of the resulting RTN, whereas supplying auxiliary entangled pairs adds bonds and increases coordination. The restriction and supply of entanglement resources thus correspond to opposite changes in the connectivity of the ferromagnetic replica model.

The lower triangular threshold relative to the square lattice suggests that supplying auxiliary entangled pairs can promote the formation and retention of extensive entanglement in quantum computers. The other route to extensive entanglement is to increase the local dimension. In an ideal Haar brickwork circuit at $p=0$, both qubits and qutrits develop a volume law \cite{b9}; the square Gaussian RTN gives the same predicted classification. In the honeycomb RTN constructed from the RQC with intragate projective noise, however, qubits lie on the area-law side while qutrits lie on the volume-law side. Increasing the local dimension thus compensates for the reduced connectivity in this construction. We therefore conjecture that qutrit quantum computers can sustain extensive entanglement under intragate projective environmental noise that destroys the volume law for qubits.

\begin{acknowledgments}
This work was supported by the
Cross-ministerial Strategic Innovation Promotion Program (SIP) of the Cabinet Office, Government of Japan
(No. 23836436), and by the MEXT Quantum Leap Flagship Program (MEXT Q-LEAP).
\end{acknowledgments}

\section*{Data availability}
The numerical data and computational codes supporting
the findings of this study are available from the
corresponding author upon reasonable request.

\appendix
\section{Endpoints and global analytic duality branches}\label{app:proof}
We prove Theorem~\ref{thm:dual_branches} by establishing a unique nondegenerate root at each $q\geq0$ and then applying the analytic implicit function theorem to obtain the global real-analytic branches.
\subsection{Global regularization of the duality equations}
The logarithmic forms of Eqs.~\eqref{eq:dual_sq}--\eqref{eq:dual_pair} are
\begin{equation}F_{\sq}(q,D)=q\log D+\tfrac12\log\Gamma(q+1)-\log Z_q(D),\end{equation}
\begin{equation}F_{\hc}(q,D)=\log Z_q(D^3)-3\log Z_q(D)+\log\Gamma(q+1),\end{equation}
\begin{equation}\begin{aligned}F_{\tri\hc}(q,D_{\tri},D_{\hc})&=q\log(D_{\tri}D_{\hc})\\&\quad-\log Z_q(D_{\tri})-\log Z_q(D_{\hc})\\&\quad+\log\Gamma(q+1).\end{aligned}\end{equation}
For $q>-1$ and bond dimensions greater than one, all Gamma-function arguments are positive, so these functions are jointly real analytic. The identities $Z_0(a)=1$ and $Z_1(a)=a$ give $F(0,D)=F(1,D)\equiv0$. Analytic divisibility by these two factors yields the unique jointly real-analytic extension of $H=F/[q(q-1)]$ in Eq.~\eqref{eq:reg}. Expanding $F$ at $r=0,1$ gives $H(0,D)=-\partial_qF(0,D)$ and $H(1,D)=\partial_qF(1,D)$, as in Eq.~\eqref{eq:reglim}. Away from $q=0,1$, the equations $H=0$ and $F=0$ are equivalent.
\subsection{Monotonicity of the auxiliary functions}
For $q>0$ and $x>0$, introduce
\begin{equation}\begin{gathered}h_q(x)=x[\psi(x+q)-\psi(x)]\\=\int_0^\infty e^{-u}g_q(u/x)\,du,\\g_q(t)=\frac{1-e^{-qt}}{1-e^{-t}}.\end{gathered}\end{equation}
The integral follows by integrating the trigamma representation over the shift from $x$ to $x+q$ and setting $u=xt$. Its monotonicity is controlled by
\begin{equation}\frac{d}{dt}\log g_q(t)=\frac{q}{e^{qt}-1}-\frac1{e^t-1}.\end{equation}
For fixed $t>0$, the function $a/(e^{at}-1)$ is strictly decreasing for $a>0$: its derivative has numerator $e^{at}(1-at)-1<0$. Hence $g_q$ increases strictly with $t$ for $0<q<1$ and decreases strictly for $q>1$. Since $g_q(0^+)=q$ and $g_q(\infty)=1$, it is bounded between $q$ and one. Dominated convergence gives $\lim_{x\to\infty}h_q(x)=q$. Pointwise strict monotonicity of $g_q(u/x)$ for $u>0$ makes $h_q$ strictly decreasing for $0<q<1$ and strictly increasing for $q>1$, with
\begin{equation}h_q(x)>q\quad(0<q<1),\qquad h_q(x)<q\quad(q>1).\end{equation}
For $q>0$, $q\ne1$, write $Q(q)=q(q-1)$. Direct differentiation gives
\begin{equation}\begin{aligned}\partial_D F_{\sq}(q,D)&=\frac{q-h_q(D)}D,\\\partial_D F_{\hc}(q,D)&=\frac3D[h_q(D^3)-h_q(D)].\end{aligned}\end{equation}
Both derivatives are negative for $0<q<1$ and positive for $q>1$ when $D>1$. Dividing by $Q(q)$ therefore gives
\begin{equation}\partial_D H_{\sq}(q,D)>0,\qquad\partial_D H_{\hc}(q,D)>0.\end{equation}
The derivative of the regularized paired function with respect to either bond dimension is the corresponding square-lattice derivative, so the same positivity applies.
\subsection{Existence and uniqueness away from the degenerate replica numbers}
Fix $q>0$, $q\ne1$, and set $\lambda(q)=\log\Gamma(q+1)$. Strict convexity of $\log\Gamma$ and $\Gamma(1)=\Gamma(2)=1$ imply $\lambda(q)<0$ for $0<q<1$ and $\lambda(q)>0$ for $q>1$; hence $\lambda(q)/Q(q)>0$. For each fixed $q$, the Gamma-ratio asymptotic $Z_q(a)/a^q\to1$ as $a\to\infty$ gives
\begin{equation}\begin{aligned}F_{\sq}(q,1)&=-\tfrac12\lambda(q),&F_{\hc}(q,1)&=-\lambda(q),\\\lim_{D\to\infty}F_{\sq}(q,D)&=\tfrac12\lambda(q),&\lim_{D\to\infty}F_{\hc}(q,D)&=\lambda(q).\end{aligned}\end{equation}
Thus both regularized functions are negative at $D=1$ and have positive limits as $D\to\infty$. Continuity, strict monotonicity, and the intermediate value theorem establish a unique root with $D>1$ for each equation. For the triangular equation, set
\begin{equation}\begin{aligned}s_q(D)&=q\log D-\log Z_q(D),\\s'_q(D)&=\frac{q-h_q(D)}D,\\s_q(1)&=-\lambda(q),\\\lim_{D\to\infty}s_q(D)&=0.\end{aligned}\end{equation}
Fix the unique honeycomb root $D_{\hc}(q)>1$. The paired equation becomes $s_q(D_{\tri})+s_q(D_{\hc})+\lambda(q)=0$. Its values at $D_{\tri}=1$ and $D_{\tri}\to\infty$ are $s_q(D_{\hc})$ and $s_q(D_{\hc})+\lambda(q)$, respectively. Strict monotonicity places $s_q(D_{\hc})$ strictly between $-\lambda(q)$ and zero. After division by $Q(q)$, the two boundary signs are negative and positive, and the derivative with respect to $D_{\tri}$ is positive. This proves existence and uniqueness of $D_{\tri}(q)>1$. Define the positive derivatives
\[a_q(D)=\frac{q-h_q(D)}{DQ(q)},\qquad b_q(D)=\frac{3[h_q(D^3)-h_q(D)]}{DQ(q)}.\]
For $\mathbf H=(H_{\hc},H_{\tri\hc})$ and variables $(D_{\hc},D_{\tri})$, the Jacobian is triangular:
\begin{equation}\begin{aligned}\mathcal J(q)&=\begin{pmatrix}b_q(D_{\hc})&0\\a_q(D_{\hc})&a_q(D_{\tri})\end{pmatrix},\\\det\mathcal J(q)&=b_q(D_{\hc})a_q(D_{\tri})>0.\end{aligned}\end{equation}
The square derivative is $a_q(D_{\sq})>0$ as well.
\subsection{Existence and uniqueness at the degenerate replica numbers}
For $r=0,1$, let $E_{\sq,r}(D)=\partial_qF_{\sq}(r,D)$ and $E_{\hc,r}(D)=\partial_qF_{\hc}(r,D)$ denote the left-hand sides of Eqs.~\eqref{eq:end_sq} and \eqref{eq:end_hc}. With $\psi_1=\psi'$ denoting the trigamma function, their derivatives are
\begin{equation}\begin{aligned}A_r(D)&=1/D-\psi_1(D+r),\\B_r(D)&=3D^2\psi_1(D^3+r)-3\psi_1(D+r).\end{aligned}\label{eq:endpoint_derivatives}\end{equation}
To distinguish the endpoint functions from $h_q$, define $\tilde h_r(x)=x\psi_1(x+r)$. For $x>0$, the integral representation $\psi_1(x)=\int_0^\infty te^{-xt}/(1-e^{-t})\,dt$ gives
\begin{equation}\tilde h_0(x):=x\psi_1(x)=\int_0^\infty e^{-u}\frac{u/x}{1-e^{-u/x}}\,du,\end{equation}
\begin{equation}\tilde h_1(x):=x\psi_1(x+1)=\int_0^\infty e^{-u}\frac{u/x}{e^{u/x}-1}\,du.\end{equation}
The function $v/(1-e^{-v})$ is strictly increasing and exceeds one, whereas $v/(e^v-1)$ is strictly decreasing and lies below one for $v>0$. Thus $\tilde h_0$ is strictly decreasing with $\tilde h_0>1$, and $\tilde h_1$ is strictly increasing with $\tilde h_1<1$. It follows that $A_0(D)<0<A_1(D)$. Moreover,
\begin{equation}B_r(D)=\frac3D[\tilde h_r(D^3)-\tilde h_r(D)],\end{equation}
so $B_0(D)<0<B_1(D)$ for $D>1$. The endpoint functions have boundary values
\begin{equation}E_{\sq,r}(1)=-\tfrac12\psi(r+1),\qquad\lim_{D\to\infty}E_{\sq,r}(D)=\tfrac12\psi(r+1),\end{equation}
\begin{equation}E_{\hc,r}(1)=-\psi(r+1),\qquad\lim_{D\to\infty}E_{\hc,r}(D)=\psi(r+1).\end{equation}
Since $\psi(1)=-\gamma<0$ and $\psi(2)=1-\gamma>0$, strict monotonicity and these opposite signs imply one root with $D>1$ for each scalar equation. For the triangular equation, set $\tilde s_r(D)=\log D-\psi(D+r)$. Its derivative is $A_r(D)$, and it varies strictly monotonically from $\tilde s_r(1)=-\psi(r+1)$ to zero. With the unique honeycomb endpoint fixed, the paired endpoint condition is $\tilde s_r(D_{\tri})+\tilde s_r(D_{\hc})+\psi(r+1)=0$. Its values at $D_{\tri}=1$ and $D_{\tri}\to\infty$ are $\tilde s_r(D_{\hc})$ and $\tilde s_r(D_{\hc})+\psi(r+1)$, respectively, and have opposite signs. Its nonzero derivative $A_r(D_{\tri})$ therefore gives a unique root with $D_{\tri}>1$. The Jacobian of the paired endpoint conditions, ordered as $(\partial_qF_{\hc},\partial_qF_{\tri\hc})$ in variables $(D_{\hc},D_{\tri})$, is
\begin{equation}\begin{aligned}J_r&=\begin{pmatrix}B_r(D_{\hc})&0\\A_r(D_{\hc})&A_r(D_{\tri})\end{pmatrix},\\\det J_r&=B_r(D_{\hc})A_r(D_{\tri}).\end{aligned}\end{equation}
Let $\epsilon_r=2r-1$. Equations~\eqref{eq:reglim} and \eqref{eq:endpoint_derivatives} then give
\begin{equation}\begin{aligned}\partial_DH_{\sq}(r,D)&=\epsilon_r A_r(D)>0,\\\partial_DH_{\hc}(r,D)&=\epsilon_r B_r(D)>0,\\\mathcal J(r)&=\epsilon_r J_r,\\\det\mathcal J(r)&=B_r(D_{\hc})A_r(D_{\tri})>0.\end{aligned}\end{equation}
Thus the regularized scalar derivatives and coupled Jacobian remain nondegenerate at both degenerate replica numbers.
\subsection{Global existence, uniqueness, and real analyticity}
\begin{proof}[Proof of Theorem~\ref{thm:dual_branches}]
The preceding sections establish a unique root with bond dimensions greater than one for every $q\geq0$ by strict monotonicity and the intermediate value theorem. They also establish a nonzero scalar derivative or nonsingular coupled Jacobian at each root. Joint real analyticity of the regularized equations therefore allows the analytic implicit function theorem to supply a unique local real-analytic solution near every $q\geq0$. The neighborhoods can be chosen so that all bond dimensions remain greater than one. On overlapping intervals in $[0,\infty)$, these solutions coincide by the pointwise uniqueness already proved, so they patch into a unique real-analytic branch for each lattice over the entire half-line. Since the equations are analytic also for $q$ slightly below zero, the branch at zero has the asserted open-neighborhood extension.
\end{proof}

\section{Replica-fit coefficients and endpoint comparisons}\label{app:fits}
Table~\ref{tab:coeff} lists the Pad\'{e} coefficients computed directly from $T_c(2),T_c(3),T_c(4)$ in Table~\ref{tab:finite}. They solve $a+bq-cqT_c(q)=T_c(q)$ at these three replica numbers. The resulting poles are $q\simeq-1.044,-1.469,-2.174$, outside $0\leq q\leq4$.
\begin{table}[!htbp]\centering\small\caption{Pad\'{e} coefficients obtained directly from the six-decimal temperatures in Table~\ref{tab:finite}.}\label{tab:coeff}
\begin{tabular}{lrrr}\toprule Lattice&$a$&$b$&$c$\\\midrule
 Triangular&2.811478947&1.250795062&0.957720101\\Square&1.600214903&0.539453938&0.680966973\\Honeycomb&0.998628029&0.230081366&0.460012452\\\bottomrule\end{tabular}\end{table}

For each lattice, $T_c^{\mathrm P}(0)=a$ and $T_c^{\mathrm P}(1)=(a+b)/(1+c)$. Both bond dimensions in Table~\ref{tab:endpoints} are obtained from this single function using $D_c^{\mathrm P}(q)=\exp[1/T_c^{\mathrm P}(q)]$. The coefficients are retained at full computational precision when evaluating the endpoints; tables display rounded values.
\begin{table}[!htbp]\centering\small\caption{Comparison of replica continuations fitted to Table~\ref{tab:finite}. For each form, $T_c(0)$ and $T_c(1)$ are evaluations of the same function. Relative temperature differences are measured against independent duality endpoints.}\label{tab:comparison}
\begin{tabular}{llrrrr}\toprule Lattice&Fit&$T_c(0)$&$T_c(1)$&$\delta_T(0)$ (\%)&$\delta_T(1)$ (\%)\\\midrule
 Triangular&Linear&2.018695&1.916324&21.451&6.874\\Triangular&Quadratic&2.229641&2.000702&13.243&2.774\\Triangular&Pad\'{e}&2.811479&2.075002&9.396&0.837\\Square&Linear&1.254743&1.192184&20.658&6.621\\Square&Quadratic&1.371410&1.238851&13.280&2.966\\Square&Pad\'{e}&1.600215&1.272880&1.188&0.300\\Honeycomb&Linear&0.841169&0.799118&18.503&5.638\\Honeycomb&Quadratic&0.908898&0.826210&11.941&2.439\\Honeycomb&Pad\'{e}&0.998628&0.841575&3.247&0.625\\\bottomrule\end{tabular}\end{table}

Table~\ref{tab:comparison} gives both endpoint temperatures and their relative differences from duality for all three continuations. We focus the finite-resolution sensitivity test on $q=4$, whose temperature is the directly sampled peak position. The $q=2,3$ inputs are finite-size extrapolations, supported by the Ising benchmark at $q=2$ and the additional numerical comparisons at $q=3$ (Appendix~\ref{app:stability}). Those comparisons also give larger temperature differences at $q=4$ than at $q=3$ on each lattice. Holding the $q=2,3$ estimates fixed isolates the effect of the third input's finite grid resolution.

We varied the $q=4$ inverse-temperature input by up to half a grid spacing about the observed peak. Using the endpoint comparison of Sec.~\ref{sec:continuation_selection}, we retained continuations satisfying $\delta_T(1)<1\%$, an operational criterion requiring subpercent agreement with the independent duality endpoint. Within this selected set, the inferred $D_c(0)$ ranges are 1.420--1.498, 1.758--1.921, and 2.465--2.777 for the triangular, square, and honeycomb lattices, respectively. The hierarchy in Eq.~\eqref{eq:hierarchy} and the phase assignments at $D=2,3$ persist throughout these ranges.

\section{Numerical stability under alternative computational settings}\label{app:stability}
We compare the main finite-replica transition temperatures with large-system BwTRG calculations at $q=3,4$ using smaller truncation cutoffs. All additional calculations used $N_{\mathrm{spin}}=2^{21}=2097152$, corresponding to $N_T=2^{21}$ for the triangular lattice and $N_T=2^{20}$ for the square and honeycomb lattices. These systems are substantially larger than those used in the finite-size analysis, and we treat residual finite-size effects as negligible at the precision of this comparison.

At $q=3$, the inverse-temperature intervals were $[0.91,0.97]$, $[1.30,1.50]$, and $[0.50,0.64]$, sampled with 60, 60, and 50 points for the square, honeycomb, and triangular lattices, respectively, using $D_{\mathrm{cut}}=28$. At $q=4$, the corresponding intervals were $[0.95,1.00]$, $[1.20,1.60]$, and $[0.55,0.70]$, each sampled with 30 points using $D_{\mathrm{cut}}=48$. The grids were uniform and included both endpoints, with $\Delta\beta=(\beta_{\max}-\beta_{\min})/(N_\beta-1)$.

These calculations probe the same permutation spin models under alternative numerical settings, with changes in truncation cutoff, system size, and sampling grid.
\begin{table}[!htbp]\centering\small\caption{Upper block: main transition-temperature estimates and additional large-system results at smaller cutoffs. Relative difference is $100|T_c^{\rm check}/T_c^{\rm main}-1|$. Lower block: $D_c^{\rm P}(0)$ from the main inputs and alternative $q=3$ or $q=3,4$ inputs, with $q=2$ fixed.}\label{tab:stability}
\resizebox{\linewidth}{!}{\begin{tabular}{lrrrrrr}\toprule Lattice&$q$&Main$\ D_{\rm cut}$&Check$\ D_{\rm cut}$&Main$\ T_c$&Check$\ T_c$&Difference (\%)\\\midrule
 Triangular&3&32&28&1.694705&1.6990&0.253\\Square&3&32&28&1.057733&1.0587&0.091\\Honeycomb&3&32&28&0.709599&0.7100&0.057\\Triangular&4&90&48&1.617647&1.6066&0.683\\Square&4&90&48&1.009174&1.0122&0.300\\Honeycomb&4&64&48&0.675676&0.6776&0.285\\\bottomrule\end{tabular}}
\medskip
\begin{tabular}{lrrr}\toprule Lattice&Main&Alternative $q=3$&Alternative $q=3,4$\\\midrule
 Triangular&1.427157&1.500332&1.557789\\Square&1.868089&1.916366&1.823568\\Honeycomb&2.722019&2.769675&2.635136\\\bottomrule\end{tabular}\end{table}

The upper block of Table~\ref{tab:stability} summarizes the transition-temperature comparison. At $q=4$, each additional calculation exhibits a single clearly identifiable specific-heat peak. The relative differences are below $0.26\%$ for $q=3$ and $0.69\%$ for $q=4$ across all three lattice geometries. This subpercent agreement supports numerical stability across the tested settings. We retain the larger $D_{\mathrm{cut}}$ in the main analysis because keeping more singular values minimizes the local SVD error at the larger retained rank in the Frobenius norm.

We also reconstruct Eq.~\eqref{eq:pade} from the reported temperatures under these alternative settings. Keeping the main $q=2$ input fixed, we replace either $q=3$ alone or both $q=3,4$ by the check values in Table~\ref{tab:stability}. Its lower block gives the resulting $D_c(0)$ values. This check uses the alternative inputs directly, with no selection on $\delta_T(1)$. Each preserves the hierarchy in Eq.~\eqref{eq:hierarchy} and the phase assignments at $D=2,3$, supporting the central physical conclusion under the tested modifications of the finite-replica inputs.

\section{Finite-size transition-peak data}\label{app:peaks}
For the main calculation, each uniform inverse-temperature grid includes both endpoints, with $\Delta\beta=(\beta_{\max}-\beta_{\min})/(N_\beta-1)$. The sampling intervals and point counts are
\begin{center}\small\setlength{\tabcolsep}{3pt}\begin{tabular}{lrrrr}\toprule Lattice&$q$&$[\beta_{\min},\beta_{\max}]$&$N_\beta$&$\Delta\beta$\\\midrule
 Triangular&2&0.525--0.575&61&0.0008333\\Triangular&3&0.530--0.640&91&0.0012222\\Triangular&4&0.550--0.700&12&0.0136364\\Square&2&0.850--0.900&80&0.0006329\\Square&3&0.910--0.970&80&0.0007595\\Square&4&0.940--1.020&12&0.0072727\\Honeycomb&2&1.200--1.400&81&0.0025000\\Honeycomb&3&1.300--1.500&80&0.0025316\\Honeycomb&4&1.260--1.660&21&0.0200000\\\bottomrule\end{tabular}\end{center}
Table~\ref{tab:peaks} lists the specific-heat peak temperatures obtained for each lattice geometry, replica number, and system size. These are the directly observed peak positions used in the finite-size analysis of Sec.~\ref{sec:method} and in the transition-temperature estimates summarized in Table~\ref{tab:finite}. For $q=2,3$, the four system sizes provide the inputs to the finite-size extrapolation in Eq.~\eqref{eq:fss}. At $q=4$, the peak positions remain unchanged across the investigated sizes within the inverse-temperature grid resolution.
\begin{table}[!htbp]\centering\small\caption{Finite-size specific-heat peak temperatures $T_{\mathrm{peak}}$ for the three PSMs. The same four physical sizes $N_{\mathrm{spin}}=512,2048,8192,32768$ correspond to $\ell=9,11,13,15$ on the triangular lattice and $\ell=8,10,12,14$ on the square and honeycomb lattices. The $q=2,3$ data enter the finite-size extrapolation; the $q=4$ values are the observed peak temperatures at the available resolution.}\label{tab:peaks}
\begin{tabular}{lrrrrrr}\toprule& & &\multicolumn{4}{c}{$N_{\mathrm{spin}}$}\\\cmidrule(lr){4-7}Lattice&$q$&$D_{\mathrm{cut}}$&512&2048&8192&32768\\\midrule
 Triangular&2&32&1.8519&1.8377&1.8293&1.8265\\Triangular&3&32&1.7166&1.7023&1.6988&1.6952\\Triangular&4&90&1.6176&1.6176&1.6176&1.6176\\Square&2&32&1.1584&1.1466&1.1408&1.1375\\Square&3&32&1.0686&1.0617&1.0591&1.0583\\Square&4&90&1.0092&1.0092&1.0092&1.0092\\Honeycomb&2&32&0.7752&0.7678&0.7634&0.7619\\Honeycomb&3&32&0.7175&0.7124&0.7111&0.7098\\Honeycomb&4&64&0.6757&0.6757&0.6757&0.6757\\\bottomrule\end{tabular}\end{table}

\section{Normalization and the entropy derivative}\label{app:normalization}
Let $\Omega_A=\tr_{\bar A}\Omega$ and $X_n=\tr\rho_A^n$, so that $R_n=\tr\Omega_A^n=\mathcal N^n X_n$. The separately averaged replicated quantities are
\begin{equation}Z_A(n,m)=\E[R_n^m],\qquad Z_0(n,m)=\E[\mathcal N^{nm}].\end{equation}
At finite volume, when the derivatives exist,
\begin{equation}\begin{aligned}\left.\partial_m(\log Z_A-\log Z_0)\right|_{m=0}&=\E[\log R_n-n\log\mathcal N]\\&=\E[\log X_n].\end{aligned}\end{equation}
This yields Eq.~\eqref{eq:quenched} and explains why its replica group has $q=mn\to0$.

The route $m=1$, $n\to1$ (hence $q\to1$) gives the ratio of separately averaged moments and its entropy derivative,
\begin{equation}\begin{gathered}\mathcal A_n=\frac{\E[\tr\Omega_A^n]}{\E[\mathcal N^n]},\\-\left.\partial_n\log\mathcal A_n\right|_{n=1}=\frac{\E[\mathcal N S_{\mathrm{vN}}(\rho_A)]}{\E[\mathcal N]}.\end{gathered}\label{eq:normweighted}\end{equation}
To derive this relation, write $U(n)=\E[\mathcal N^n X_n]$ and $V(n)=\E[\mathcal N^n]$. Because $X_1=1$ and $X'_1=-S_{\mathrm{vN}}$,
\begin{align}U(1)&=V(1)=\E[\mathcal N],\\U'(1)&=\E[\mathcal N\log\mathcal N]-\E[\mathcal N S_{\mathrm{vN}}],\\V'(1)&=\E[\mathcal N\log\mathcal N].\end{align}
Differentiating $\log(U/V)$ proves Eq.~\eqref{eq:normweighted}. Equivalently, the measure is $dP_1=\mathcal N\,dP/\E[\mathcal N]$, corresponding to norm weighting in measurement-generated Gaussian networks \cite{b25,b26}. The difference from the ordinary average is
\begin{equation}\frac{\E[\mathcal N S_{\mathrm{vN}}]}{\E[\mathcal N]}-\E[S_{\mathrm{vN}}]=\frac{\operatorname{Cov}(\mathcal N,S_{\mathrm{vN}})}{\E[\mathcal N]}.\end{equation}
Equality follows for deterministic normalization or appropriate decorrelation; concentration sufficient to equate an entropy density must be established in the limit used.

To connect the endpoint to an entropy singularity, one must specify the order of the replica and thermodynamic limits and determine whether the singular twist free energy has a nonzero term linear in $n-1$. A singular contribution beginning at order $(n-1)^2$ vanishes under the first derivative at $n=1$. The boundary response at first order therefore supplies the relevant physical test.
\bibliography{references}
\end{document}